\def\EnableExternalizedPlots{1}
\documentclass[letterpaper, journal]{IEEEtran}
\usepackage[caption=false,font=normalsize,labelfont=sf,textfont=sf]{subfig}
\usepackage{graphicx} 
\usepackage{blindtext}
\usepackage{amssymb}
\usepackage{amsmath}
\usepackage{bm}
\usepackage{tikz}
\usetikzlibrary{calc}
\usetikzlibrary{arrows.meta, positioning, fit, backgrounds}
\usetikzlibrary{intersections,arrows.meta,calc,patterns}
\usetikzlibrary{external}
\usepackage{pgfplots}
\usepgfplotslibrary{groupplots}
\pgfplotsset{compat=1.18}
\usepackage{stfloats}  
\usepackage{algorithm}
\usepackage[noend]{algcompatible} 
\usepackage{algpseudocode}        
\usepackage{hyperref}
\usepackage{glossaries}
\usepackage{float}
\usepackage{xcolor}
\usepackage{siunitx}
\usepackage{url} 
\usepackage{cite}
\usepackage{enumitem}
\usetikzlibrary{shapes}
\usetikzlibrary{decorations.pathreplacing}
\usepackage{bbm}
\usetikzlibrary{fit,backgrounds,shapes.misc}

\usepackage{balance}
 \usepackage{orcidlink}
\usepgfplotslibrary{fillbetween}
\usetikzlibrary{intersections,arrows.meta}
\usetikzlibrary{patterns}
\hypersetup{
	colorlinks=true,
	linkcolor=blue,   
	citecolor=blue,
	urlcolor=black
}
\glsdisablehyper  
\newtheorem{proposition}{Proposition}

\usetikzlibrary{arrows.meta}

\tikzset{
	problem/.style={
		rectangle,
		draw,
		rounded corners,
		minimum width=1.8cm,
		minimum height=0.8cm,
		align=center
	},
	arrow/.style={-{Latex}, thick},
	doublearrow/.style={<->, thick}
}
\input{antStyles/satellite.sty}
\input{antStyles/person.sty}
\input{antStyles/phone.sty}
\input{antStyles/bs.sty}
\input{antStyles/car.sty}
\definecolor{teal}{RGB}{0,136,120}  
\input{antStyles/slimsatellite.sty}
\input{antStyles/slimbs.sty}
\input{antStyles/slimcar.sty}

\definecolor{myblue}{RGB}{0,104,180}
\definecolor{myred}{RGB}{244,161,152}
\definecolor{mydarkred}{RGB}{157,34,70}
\definecolor{mygreen}{RGB}{0,136,120}
\definecolor{mypantone}{RGB}{59,41,106}
\definecolor{myblue2}{RGB}{31,78,121}
\definecolor{myorange}{RGB}{230,126,34}
\definecolor{navy}{RGB}{0,73,114}
\definecolor{teal}{RGB}{0,136,120}

\newcommand{\sm}[1]{\textcolor{black!100}{#1}}

\makeatletter
\pgfarrowsdeclare{halflatex}{halflatex}
{
	\pgfarrowsleftextend{0pt}
	\pgfarrowsrightextend{0mm}
}
{
	\pgfsetlinewidth{1.7pt}
	\pgfpathmoveto{\pgfpoint{0pt}{0pt}}
	\pgfpathlineto{\pgfpoint{-3mm}{1mm}} 
	\pgfusepathqstroke
}
\makeatother
 	 
\makeatletter
\pgfarrowsdeclare{halflatexdown}{halflatexdown}
{
	\pgfarrowsleftextend{0pt}
	\pgfarrowsrightextend{0mm}
}
{
	\pgfsetlinewidth{1.7pt}
	\pgfpathmoveto{\pgfpoint{0pt}{0pt}}
	\pgfpathlineto{\pgfpoint{-2.8mm}{-1mm}} 
	\pgfusepathqstroke
}
\makeatother

\tikzset{
	halfarrow1/.style={
		-{halflatex},
		line width=1.3pt,
		line cap=round
	},
	halfarrow2/.style={
		-{halflatexdown},
		line width=1.7pt,
		line cap=round
	}
}

\newacronym{3gpp}{3GPP}{$\text{3}^{\text{rd}}$ generation partnership project}
\newacronym{5g}{5G}{fifth-generation}
\newacronym{6g}{6G}{sixth-generation}

\newacronym{bcd}{BCD}{block cooordinate descent}
\newacronym{bs}{BS}{base-station}
\newacronym{bw}{BW}{bandwidth}

\newacronym{cdf}{CDF}{cumulative distribution function}
\newacronym{csi}{CSI}{channel state information}

\newacronym{dl}{DL}{downlink}
\newacronym{drl}{DRL}{deep-reinforcement learning}
\newacronym{dtc}{DTC}{direct-to-cell}

\newacronym{ecef}{ECEF}{earth-centered, earth-fixed}
\newacronym{efc}{EFC}{Earth-fixed cell}
\newacronym{emc}{EMC}{Earth-moving cell}

\newacronym{fdd}{FDD}{frequency-division duplex}
\newacronym{fspl}{FSPL}{free-space path loss}

\newacronym{gnb}{gNB}{next-generation node-B}
\newacronym{gnss}{GNSS}{global navigation satellite system}
\newacronym{geo}{GEO}{geostationary Earth orbit}
\newacronym{iot}{IoT}{internet-of-things}
\newacronym{isl}{ISL}{inter-satellite-link}

\newacronym{leo}{LEO}{low Earth orbit}
\newacronym{los}{LOS}{line-of-sight}

\newacronym{mab}{MAB}{multi-arm bandit}
\newacronym{meo}{MEO}{medium Earth orbit }
\newacronym{mimo}{MIMO}{multiple-input multiple-output}
\newacronym{milp}{MILP}{mixed integer linear program}
\newacronym{minlp}{MINLP}{mixed integer non-linear program}
\newacronym{mrc}{MRC}{maximum-ratio combiner}
\newacronym{mrt}{MRT}{maximum-ratio transmission}

\newacronym{ned}{NED}{North-East-Downward}
\newacronym{neu}{NEU}{North-East-Upward}
\newacronym{ntn}{NTN}{non-terrestrial network}
\newacronym{nlos}{NLOS}{non-line-of-sight}
\newacronym{ngeo}{NGEO}{non-geostationary Earth orbit}

\newacronym{ofdm}{OFDM}{orthogonal-frequency division multiplexing}

\newacronym{pss}{PSS}{primary synchronization signal}
\newacronym{prach}{PRACH}{physical random access channel}

\newacronym{qos}{QoS}{quality-of-service}

\newacronym{ran}{RAN}{radio-access network}
\newacronym{rao}{RAO}{random access opportunity}

\newacronym{sa}{SA}{simulated annealing}
\newacronym{se}{SE}{spectral efficiency}
\newacronym{snr}{SNR}{signal-to-noise ratio}
\newacronym{sinr}{SINR}{signal-to-noise plus interference ratio}
\newacronym{ssb}{SSB}{synchronization signal block}
\newacronym{sss}{SSS}{secondary synchronization signal}

\newacronym{tdd}{TDD}{time-division duplex}
\newacronym{tn}{TN}{terrestrial network}

\newacronym{ue}{UE}{user-equipment}
\newacronym{ul}{UL}{uplink}
\newacronym{upa}{UPA}{uniform-planar array}

\newacronym{wrt}{w.r.t.}{with respect to}

\glsenableentrycount

\definecolor{myblue}{RGB}{0,104,180}
\definecolor{myred}{RGB}{244,161,152}
\definecolor{mydarkred}{RGB}{157,34,70}
\definecolor{mygreen}{RGB}{0,136,120}
\definecolor{mypantone}{RGB}{59,41,106}

\providecommand{\PlotMarkSize}{1.8pt}
\pgfplotsset{
	ieee axis/.style={
		axis line style={line width=0.5pt},
		every tick/.style={black, line width=0.4pt},
		tick align=inside,
		tick pos=both,
		major tick length=2.5pt,
		minor tick length=1.5pt,
		grid=major,
		major grid style={line width=0.25pt, draw=black!15},
		minor grid style={line width=0.2pt, draw=black!7},
		label style={font=\footnotesize},
		tick label style={font=\footnotesize},
		legend cell align=left,
		legend style={
			font=\footnotesize,
			draw=black!50, line width=0.4pt,
			fill=white, fill opacity=0.8, text opacity=1,
			rounded corners=4pt,
			inner xsep=1.5pt, inner ysep=1pt,
			nodes={inner sep=1.2pt, text depth=0.15em},
		},
		legend image code/.code={%
			\draw[mark repeat=2, mark phase=2, ##1, mark indices={2},
			fill opacity=1]
			plot coordinates {(0cm,0cm) (0.25cm,0cm) (0.5cm,0cm)};%
		},
	},
	ieee curve/.style={
		line width=1pt,
		mark options={solid, fill=white, line width=0.6pt},
	},
	curve red/.style   ={ieee curve, color=mydarkred, mark=*,
		mark size=\PlotMarkSize},
	curve blue/.style  ={ieee curve, color=myblue,    mark=square*,
		mark size=0.93*\PlotMarkSize},
	curve green/.style ={ieee curve, color=mygreen,   mark=diamond*,
		mark size=1.3*\PlotMarkSize},
	curve orange/.style={ieee curve, color=myorange,  mark=triangle*,
		mark size=1.3*\PlotMarkSize},
	curve purple/.style={ieee curve, color=mypantone, mark=pentagon*,
		mark size=1.12*\PlotMarkSize},
	curve ref/.style   ={ieee curve, color=black, dashed, mark=triangle*,
		mark size=1.3*\PlotMarkSize,
		every mark/.append style={rotate=180}},
}

\def\BibTeX{{\rm B\kern-.05em{\sc i\kern-.025em b}\kern-.08em
		T\kern-.1667em\lower.7ex\hbox{E}\kern-.125emX}}

\allowdisplaybreaks[3]
\newif\ifUseExternalizedPlots
\ifdefined\EnableExternalizedPlots
	\UseExternalizedPlotstrue
\else
	\UseExternalizedPlotsfalse
\fi

\newcommand{\FinishExternalizedFigure}{%
	\ifUseExternalizedPlots
		\tikzexternaldisable
	\fi
}

\newcommand\submittedtext{%
	\footnotesize This work has been submitted to the IEEE for possible publication. Copyright may be transferred without notice, after which this version may no longer be accessible.}

\newcommand\submittednotice{%
	\begin{tikzpicture}[remember picture,overlay]
		\node[anchor=south,yshift=10pt] at (current page.south) {\fbox{\parbox{\dimexpr0.65\textwidth-\fboxsep-\fboxrule\relax}{\submittedtext}}};
	\end{tikzpicture}%
}

\title{{Decoupled Access for Integrated Terrestrial--Non-Terrestrial Networks}}
\author{%
	Sourav Mukherjee, \orcidlink{0000-0003-3357-4396}~\IEEEmembership{Graduate Student Member,~IEEE}, 
	Bho Matthiesen,  \orcidlink{0000-0002-4582-3938}~\IEEEmembership{Senior Member,~IEEE}, 
	Dirk W\"ubben,  \orcidlink{0000-0003-3854-6140}~\IEEEmembership{Senior Member,~IEEE}, 
	Armin Dekorsy,  \orcidlink{0000-0002-5790-1470}~\IEEEmembership{Senior Member,~IEEE}, 
	Petar Popovski,  \orcidlink{0000-0001-6195-4797}~\IEEEmembership{Fellow,~IEEE}
	\thanks{
		This work was supported by the Federal Ministry of Research, Technology and Space (BMFTR) of Germany under grants 16KIS2428K (6G-Coverage) and 16KIS2408 (Open6GHub+).
	}%
	\thanks{Sourav Mukherjee, Dirk W\"ubben, and Armin Dekorsy are with the
		Gauss-Olbers Center and the Department of Communications Engineering,
		University of Bremen, 28359 Bremen, Germany (e-mail: mukherjee@ant.uni-bremen.de; wuebben@ant.uni-bremen.de; dekorsy@ant.uni-bremen.de).}
	\thanks{Bho Matthiesen is with the
		Department of Communications Engineering,
		Paderborn University, 33098 Paderborn, Germany (e-mail: matthiesen@nt.uni-paderborn.de).}
	\thanks{Petar Popovski is with the Department of Electronic Systems, Aalborg
		University, 9100 Aalborg, Denmark, and also with the Department of Communications Engineering, University of Bremen, 28359 Bremen, Germany
		(e-mail: petarp@es.aau.dk).}
	
}

\ifUseExternalizedPlots
\fi
\begin{document}
\FinishExternalizedFigure
\bstctlcite{IEEEexample:BSTcontrol}
	
	\maketitle
	\submittednotice
		
\begin{abstract}
Integrated terrestrial and non-terrestrial networks (TN-NTN) conventionally handover the uplink (UL) and downlink (DL) jointly, while existing decoupled access schemes often prescribe a fixed order, such as UL via TN and DL via NTN. However, there remains a gap in characterizing the transition region when a user moves from TN connectivity to NTN or vice versa. In this context, fixing a transition order, such as TN-UL and TN-DL, followed by TN-UL and NTN-DL, and finally NTN-UL and NTN-DL, is a convenient choice. We show that this fixed assignment can be suboptimal considering network conditions, and that the transition order depends on the channel, offered rate, bandwidth, and NTN usage cost in the UL and DL directions. Towards this, we propose a \emph{partial handover} framework in which the UL and DL transition independently between the TN and NTN. Further, we formulate the association as a utility-maximization problem that balances achievable rate and NTN usage cost, and derive its closed-form solution. Based on this result, we characterize the \emph{split region}, where the UL and DL are served by different networks, determine its extent, and derive the corresponding handover boundaries. This leads to a simple criterion that determines which direction transitions first. The analysis shows that this transition order is governed by a defined scalar quantity relative NTN handover pressure of the two directions. This provides a simple criterion to decide which direction should move first and, for a given set of parameters, whether the links should be decoupled at all.
\end{abstract}
		\glsresetall 

\section{Introduction}

\Glspl{ntn} are expected to complement \glspl{tn} in future wireless systems by extending connectivity beyond the coverage of terrestrial infrastructure. Consequently, a user may initially be served by the \gls{tn} and later transition to the \gls{ntn} as the terrestrial link degrades. Such a transition is commonly treated as a single handover event, where the \gls{ul} and \gls{dl} move jointly from one network to the other. However, the two transmission directions generally experience different link conditions because of their different transmit powers, antenna gains, carrier frequencies, and available radio resources. Therefore, during the transition from \gls{tn} to \gls{ntn}, one transmission direction may become preferable for \gls{ntn} service earlier than the other.

This directional asymmetry motivates decoupled \gls{ul}-\gls{dl} access, where each direction can independently select its serving network. Decoupled access has been extensively studied in terrestrial heterogeneous networks~\cite{Boccardi2016}, and has more recently been considered in networks involving non-terrestrial nodes. In~\cite{Veisi2026}, the authors propose networks in which the \gls{dl} is served by the \gls{ntn}, while the \gls{ul} remains connected to the \gls{tn}. This kind of decoupled association has also been studied for aerial-terrestrial heterogeneous networks~\cite{Arif2020} and heterogeneous satellite networks~\cite{Liu2023}. In parallel, \gls{tn}-\gls{ntn} multi-connectivity has been investigated for simultaneously exploiting terrestrial and satellite links~\cite{López2022,Ramírez-Arroyo2025}, while mobility management and handover between the two networks have been considered in~\cite{Tello-Oquendo2024,Wang2024}.

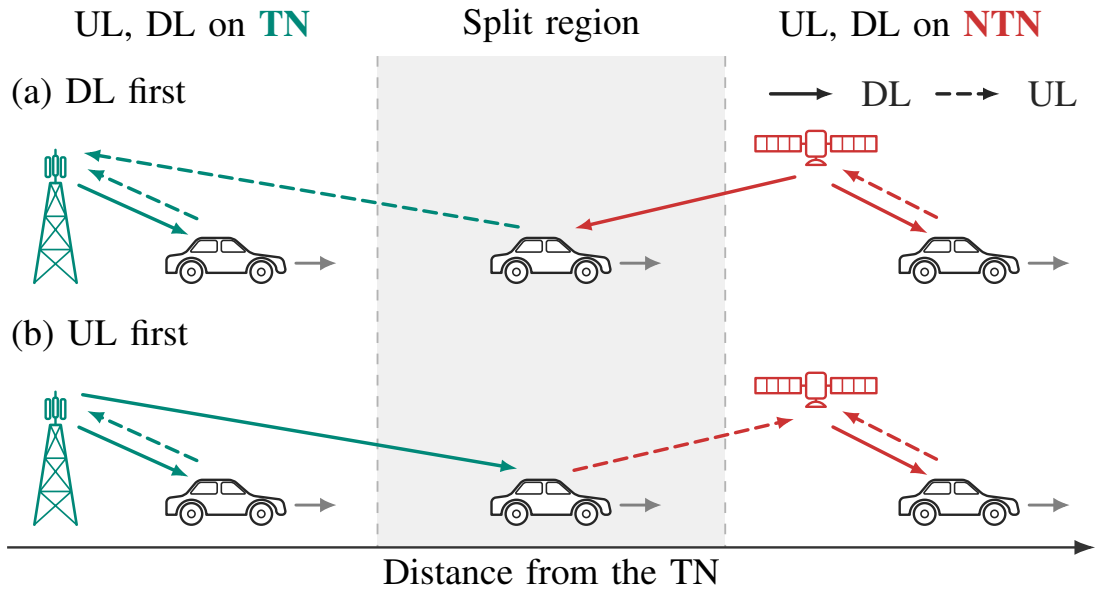
\begin{figure}
	\centering
	\begin{tikzpicture}[
		font=\scriptsize,
		link/.style={-{Latex[length=1.15mm,width=0.85mm]}, line width=0.65pt, line cap=round},
		dl/.style={link},
		ul/.style={link, dash pattern=on 2.4pt off 1.5pt},
		tn/.style={teal},
		ntn/.style={red!60!gray},
		motion/.style={-{Latex[length=1.1mm,width=1mm]}, black!50, line width=0.55pt, line cap=round},
		]
		\def\W{7.2}      
		\def\xA{2.45}    
		\def\xB{4.75}    
		\def\yT{1.5}     
		\def\dR{1.6}     
		\def\yAx{-1.75}  
		\def\xa{1.45}    
		\def\xb{3.60}    
		\def\xc{6.30}    
		\def\scene{%
			\slimbs{(0.32,0)}{0}{1}{tn}
			\slimsatellite{(5.35,0.92)}{0}{1}{ntn}
			\foreach \x in {\xa,\xb,\xc} {
				\slimcar{(\x,0)}{0}{1.1}{black!85}
				\draw[motion] (\x+0.46,0.13) -- ++(0.27,0);
			}
			\coordinate (BS)   at (0.50,0.70);       
			\coordinate (BS2)  at (0.50,0.86);       
			\coordinate (SATL) at (5.21,0.70);       
			\coordinate (SATR) at (5.49,0.70);       
			\coordinate (U1)   at (\xa-0.22,0.37);
			\coordinate (U2L)  at (\xb-0.22,0.37);
			\coordinate (U2R)  at (\xb+0.15,0.36);
			\coordinate (U3)   at (\xc-0.18,0.38);
		}
		\def\linkpair#1#2#3{%
			\draw[dl,#3] ($(#1)!0.6mm!-90:(#2)$) -- ($(#2)!0.6mm!90:(#1)$);
			\draw[ul,#3] ($(#2)!0.6mm!-90:(#1)$) -- ($(#1)!0.6mm!90:(#2)$);
		}
		\fill[black!6] (\xA,\yT) rectangle (\xB,\yAx);
		\draw[black!30, line width=0.35pt, dash pattern=on 2pt off 2pt]
		(\xA,\yT) -- (\xA,\yAx) (\xB,\yT) -- (\xB,\yAx);
		\node at ({\xA/2},\yT+0.2) {UL, DL on \textcolor{teal}{\textbf{TN}}};
		\node at ({(\xA+\xB)/2},\yT+0.2) {Split region};
		\node at ({(\xB+\W)/2},\yT+0.2) {UL, DL on \textcolor{red!60!gray}{\textbf{NTN}}};
		\scene
		\node[anchor=west, inner sep=0pt] at (0.02,1.25) {(a) DL first};
		\linkpair{BS}{U1}{tn}
		\draw[ul,tn]  (U2L) -- (BS2);
		\draw[dl,ntn] (SATL) -- (U2R);
		\linkpair{SATR}{U3}{ntn}
		\draw[dl,black!85] (5.05,1.25) -- ++(0.42,0) node[right=1.5pt] {DL};
		\draw[ul,black!85] (6.15,1.25) -- ++(0.42,0) node[right=1.5pt] {UL};
		\begin{scope}[yshift=-\dR cm]
			\scene
			\node[anchor=west, inner sep=0pt] at (0.02,1.25) {(b) UL first};
			\linkpair{BS}{U1}{tn}
			\draw[dl,tn]  (BS2) -- (U2L);
			\draw[ul,ntn] (U2R) -- (SATL);
			\linkpair{SATR}{U3}{ntn}
		\end{scope}
		\draw[-{Latex[length=1.4mm,width=1mm]}, black!80, line width=0.45pt] (0,\yAx) -- (\W,\yAx);
		\node[anchor=north, inner sep=2pt] at ({\W/2},\yAx) {Distance from the TN};
	\end{tikzpicture}%
		\caption{Illustration of the proposed UL-DL partial handover for a user moving away from the TN. The UL and DL are handed over from the TN to the NTN at different distances, creating a split region in which one direction is already served by the NTN while the other is still served by the TN. The direction handed over first from TN to NTN, is (a) the DL or (b) the UL.}
	\label{fig:1}
	\vspace{-15pt}
\end{figure}

Existing works demonstrate the benefits of decoupled access and \gls{tn}-\gls{ntn} connectivity; however, they do not characterize how the two transmission directions should transition as a user moves from the \gls{tn} to the \gls{ntn} or vice versa. For example, when a user is moving from \gls{tn}-to-\gls{ntn}, one possible sequence is to initially serve both the \gls{ul} and \gls{dl} through the \gls{tn}, then move the \gls{dl} to the \gls{ntn} while keeping the \gls{ul} with the \gls{tn}, and finally transition both directions to the \gls{ntn}. Although such a fixed sequence is a convenient choice, it may not be optimal, as the \gls{ul} and \gls{dl} have different available bandwidth and link conditions. This might lead to the \cgls{ul} transitioning to the \cgls{ntn} first due to the combined effect of the \cgls{snr}, available bandwidth, and the cost of using the \cgls{ntn}.
Similarly, forcing both directions to handover jointly overlooks the benefits of decoupling. Therefore, the serving network and handover point should be determined separately for each transmission direction based on the network conditions. This may result in different \gls{ul} and \gls{dl} handover boundaries, creating an intermediate \emph{split region} where one direction is served by the \gls{ntn} while the other remains associated with the \gls{tn}, as illustrated in Fig.~\ref{fig:1}. Hence, both the transition order and the extent of the split region should be determined by the system conditions rather than prescribed a priori. To the best of our knowledge, the existing literature lacks an analytical characterization of the split region and the conditions governing its transition order.

To address this, we develop a partial handover framework for integrated \gls{tn}-\gls{ntn} systems, where the \gls{ul} and \gls{dl} transition independently between a \gls{tdd} \gls{tn} and a \gls{fdd} \gls{ntn}, while the direction remaining with the \gls{tn} is migrated to the corresponding \gls{ntn} carrier during the split region. We formulate the joint \gls{ul}-\gls{dl} association and power-control problem as a utility maximization that accounts for the achievable rates and the additional cost of using the \gls{ntn}. We then derive the association rule in closed form for both transmission directions. Based on this solution, we obtain \gls{ul} and \gls{dl} handover boundaries, and characterize the resulting split region, including when it appears, its extent, and its dependence on the \gls{ntn} usage cost. Finally, we define a combined metric, termed the \emph{relative \cgls{ntn} handover pressure}, which provides a simple criterion for determining whether the \cgls{ul} or the \cgls{dl} transitions first during the user's movement from the \cgls{tn} toward the \cgls{ntn}.

\section{System Model}
\label{sec:ii}
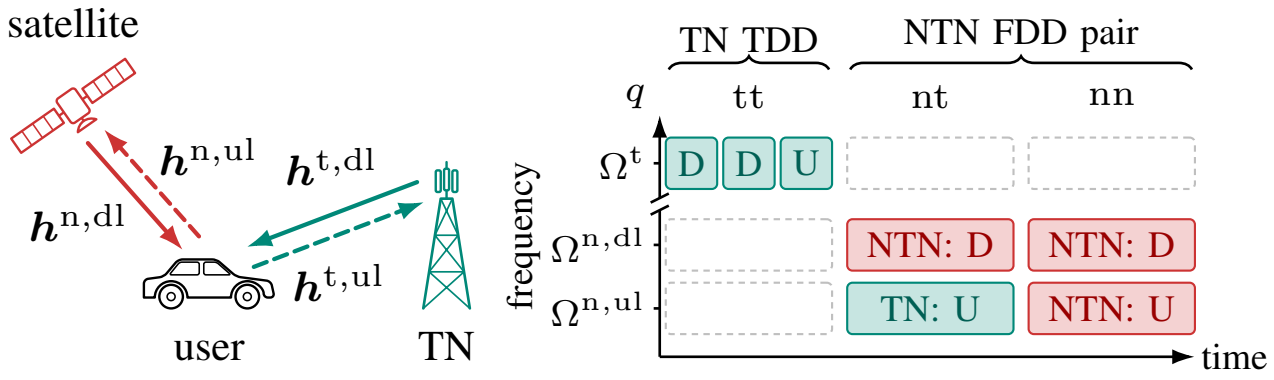
\begin{figure}[t]
	\centering
	\footnotesize{
		\begin{tikzpicture}
			\tikzset{
				link/.style={-{Latex[length=1.7mm,width=1.2mm]}, line width=0.8pt, line cap=round},
				dl/.style={link},
				ul/.style={link, dash pattern=on 2.6pt off 1.5pt},
				res/.style={
					rectangle,
					rounded corners=1pt,
					inner sep=0pt,
					minimum height=3.4mm,
					font=\scriptsize
				},
				tnres/.style={
					res,
					fill=teal!22,
					draw=teal,
					text=teal!70!black
				},
				ntnres/.style={
					res,
					fill=red!60!gray!22,
					draw=red!60!gray,
					text=red!60!black
				},
				offres/.style={
					res,
					draw=black!25,
					dash pattern=on 1.2pt off 1pt
				},
				hdr/.style={
					font=\scriptsize,
					inner sep=1pt
				},
				grpbrace/.style={
					decorate,
					decoration={brace, amplitude=2.5pt},
					line width=0.5pt
				},
			}
			
			\coordinate (sat1) at (-1.85,1.35);
			\coordinate (ue1) at (-0.95,0);
			\coordinate (bs1) at (0.62,0);
			
			\slimsatellite{($(sat1)+(0,-0.01)$)}{35}{1.15}{red!60!gray}
			\slimcar{(ue1)}{0}{1.2}{black}
			\slimbs{(bs1)}{0}{1.1}{teal}
			
			\coordinate (sat1_anchor) at ($(sat1)+(0.15,-0.21)$);  
			\coordinate (ue1_anchor_n) at ($(ue1)+(-0.12,0.43)$);  
			\coordinate (ue1_anchor_t) at ($(ue1)+(0.27,0.34)$);   
			\coordinate (bs1_anchor) at ($(bs1)+(-0.17,0.77)$);    
			
			\draw[dl, red!60!gray]
			($(sat1_anchor)!0.7mm!-90:(ue1_anchor_n)$) -- ($(ue1_anchor_n)!0.7mm!90:(sat1_anchor)$)
			node[midway, anchor=north east, inner sep=1pt, text=black]
			{$\bm h^{\mathrm{n,dl}}$};
			
			\draw[ul, red!60!gray]
			($(ue1_anchor_n)!0.7mm!-90:(sat1_anchor)$) -- ($(sat1_anchor)!0.7mm!90:(ue1_anchor_n)$)
			node[midway, anchor=south west, inner sep=1pt, text=black]
			{$\bm h^{\mathrm{n,ul}}$};
			
			\draw[dl, teal]
			($(bs1_anchor)!0.7mm!-90:(ue1_anchor_t)$) -- ($(ue1_anchor_t)!0.7mm!90:(bs1_anchor)$)
			node[midway, above=2.5pt, text=black]
			{$\bm h^{\mathrm{t,dl}}$};
			
			\draw[ul, teal]
			($(ue1_anchor_t)!0.7mm!-90:(bs1_anchor)$) -- ($(bs1_anchor)!0.7mm!90:(ue1_anchor_t)$)
			node[midway, below=2.5pt, text=black]
			{$\bm h^{\mathrm{t,ul}}$};
			
			\node[anchor=base] at ($(ue1)+(0,-0.34)$) {user};
			\node[anchor=base] at ($(bs1)+(0,-0.34)$) {TN};
			\node[anchor=south] at ($(sat1)+(0,0.34)$) {satellite};
			
			\begin{scope}[shift={(1.45,-0.38)}]
				
				\def\xl{0.62}
				\def\cw{1.10}
				\def\cg{0.10}
				
				\def\yt{1.34}
				\def\yd{0.80}
				\def\yu{0.38}
				
				\pgfmathsetmacro{\ca}{\xl+0.5*\cw}
				\pgfmathsetmacro{\cb}{\ca+\cw+\cg}
				\pgfmathsetmacro{\cc}{\cb+\cw+\cg}
				\pgfmathsetmacro{\sw}{(\cw-0.08)/3}
				
				\draw[line width=0.5pt]
				(\xl-0.04,0.06) -- (\xl-0.04,1.03);
				
				\draw[
				-{Latex[length=1.5mm,width=1mm]},
				line width=0.5pt
				]
				(\xl-0.04,1.11) -- (\xl-0.04,1.66);
				
				\draw[line width=0.5pt]
				(\xl-0.10,1.00) -- (\xl+0.02,1.06);
				
				\draw[line width=0.5pt]
				(\xl-0.10,1.08) -- (\xl+0.02,1.14);
				
				\node[
				hdr,
				rotate=90
				]
				at (-0.32,0.86) {frequency};
				
				\foreach \y/\lab in {
					\yt/{\mathrm{t}},
					\yd/{\mathrm{n,dl}},
					\yu/{\mathrm{n,ul}}
				}{
					\draw[line width=0.5pt]
					(\xl-0.08,\y) -- (\xl-0.04,\y);
					
					\node[
					hdr,
					anchor=east
					]
					at (\xl-0.09,\y)
					{$\Omega^{\lab}$};
				}
				
				\node[
				hdr,
				anchor=east
				]
				at (\xl-0.09,1.78)
				{$q$};
				
				\foreach \c/\q in {
					\ca/tt,
					\cb/nt,
					\cc/nn
				}{
					\node[hdr]
					at (\c,1.78)
					{$\mathrm{\q}$};
				}
				
				\draw[grpbrace]
				(\ca-0.5*\cw+0.02,1.96)
				--
				(\ca+0.5*\cw-0.02,1.96)
				node[midway, above=2pt, hdr]
				{TN TDD};
				
				\draw[grpbrace]
				(\cb-0.5*\cw+0.02,1.96)
				--
				(\cc+0.5*\cw-0.02,1.96)
				node[midway, above=2pt, hdr]
				{NTN FDD pair};
				
				\node[
				tnres,
				minimum width=\sw cm
				]
				at (\ca-\sw-0.04,\yt)
				{D};
				
				\node[
				tnres,
				minimum width=\sw cm
				]
				at (\ca,\yt)
				{D};
				
				\node[
				tnres,
				minimum width=\sw cm
				]
				at (\ca+\sw+0.04,\yt)
				{U};
				
				\node[
				offres,
				minimum width=\cw cm
				]
				at (\ca,\yd) {};
				
				\node[
				offres,
				minimum width=\cw cm
				]
				at (\ca,\yu) {};
				
				\node[
				offres,
				minimum width=\cw cm
				]
				at (\cb,\yt) {};
				
				\node[
				ntnres,
				minimum width=\cw cm
				]
				at (\cb,\yd)
				{NTN: D};
				
				\node[
				tnres,
				minimum width=\cw cm
				]
				at (\cb,\yu)
				{TN: U};
				
				\node[
				offres,
				minimum width=\cw cm
				]
				at (\cc,\yt) {};
				
				\node[
				ntnres,
				minimum width=\cw cm
				]
				at (\cc,\yd)
				{NTN: D};
				
				\node[
				ntnres,
				minimum width=\cw cm
				]
				at (\cc,\yu)
				{NTN: U};
				
				\draw[
				-{Latex[length=1.5mm,width=1mm]},
				line width=0.5pt
				]
				(\xl-0.04,0.06)
				--
				(\cc+0.5*\cw,0.06)
				node[hdr, anchor=west]
				{time};
				
			\end{scope}
			
		\end{tikzpicture}
	}
	
	\caption{
		System model. (Left) DL and UL links between the user, TN, and satellite. (Right) TN-to-NTN transition through association states $q\in\{\mathrm{tt},\mathrm{nt},\mathrm{nn}\}$, where the first and second entries denote DL and UL associations, respectively. Initially, both directions use the TDD TN ($\mathrm{tt}$). During partial handover ($\mathrm{nt}$), the DL moves to the NTN, while the TN-served UL is migrated to the NTN UL carrier. Finally, both directions are served by the NTN over its FDD carrier pair ($\mathrm{nn}$).}
	\label{fig:3}
	\vspace{-16pt}
\end{figure}

Consider a system with a \cgls{tn} \cgls{bs} and a satellite providing \cgls{ntn} service to a single-antenna user, as illustrated in Fig.~\ref{fig:3}. The \cgls{tn} operates in \gls{tdd} mode with carrier frequency $\Omega^{\mathrm{t}}$ and bandwidth $B^{\mathrm{t}}$. In \cgls{tdd}, the fractions of the time resources assigned to the \cgls{dl} and \cgls{ul} are denoted by $\alpha^{\mathrm{dl}}$ and $\alpha^{\mathrm{ul}}$, respectively, such that $\alpha^{\mathrm{dl}}+\alpha^{\mathrm{ul}}=1$. In contrast, the \cgls{ntn} operates in \gls{fdd} mode carrier frequency $\Omega^{\mathrm{n,dl}}$ for \cgls{dl} and $\Omega^{\mathrm{n,ul}}$ for \cgls{ul}, with corresponding bandwidths $B^{\mathrm{n,dl}}$ and $B^{\mathrm{n,ul}}$.
For ease of exposition, we denote the network by $j\in\{\mathrm{t,n}\}$, where $\mathrm{t}$ and $\mathrm{n}$ represent the \cgls{tn} and \cgls{ntn}, respectively; and $j$ is equipped with $N^j$ antennas. Further, we denote the network association variables of user for \cgls{dl} and \cgls{ul} as $d^j$ and $u^j\in\{0,1\}$, respectively. Where, $d^j = 1$ and $u^j = 1$ implies network $j$ is serving the user in \cgls{dl} and \cgls{ul}, respectively. 
We define the \textit{split region} as the region, where the user is served by  both \cgls{tn} and \cgls{ntn} in the decoupled mode. When both directions are served by the \cgls{tn}, the user operates in the native \gls{tdd} mode. However, in the split region, the user migrates to the \cgls{ntn} \gls{fdd} pair while the two directions can remain associated with different networks. Thus, if one direction is served by the \cgls{ntn}, the direction remaining with the \cgls{tn} is shifted to the corresponding \cgls{ntn} carrier, as illustrated in Fig. \ref{fig:3}. We assume that the \cgls{tn} supports operation over these carriers and that the required resources are coordinated between the two networks.

To keep the carrier migration separate from the association decision, we consider a \textit{rate-preserving migration}, in which sufficient resources are allocated on the corresponding \cgls{ntn} carrier to maintain the rate of the direction remaining with the \cgls{tn}. This allows the user's native \cgls{tn} resources to be released while preserving the rate of the migrated link. We assume that such a migration is feasible throughout the split region.

Let $\bm h^{\mathrm{t},r}(\Omega)\in\mathbb{C}^{N^{\mathrm t}}$ denote the \cgls{tn} channel in direction $r\in\{\mathrm{dl,ul}\}$ operated at frequency $\Omega$, and $\bm h^{\mathrm{n},r}\in\mathbb{C}^{N^{\mathrm n}}$ denote the corresponding \cgls{ntn} channel. We model the channel as 
$
\bm h^{\mathrm{t},r}(\Omega)
=\sqrt{\beta^{\mathrm{t}}(\Omega)}\,\bm b^{\mathrm{t},r}
$ and $
\bm h^{\mathrm{n},r}
=\sqrt{\beta^{\mathrm{n},r}}\,\bm b^{\mathrm{n},r},$
where the path losses are expressed as {\small \begin{align}
&\beta^{\mathrm{t}}(\Omega)
=\left(\frac{c}{4\pi m_0\Omega}\right)^2
\left(\frac{m_0}{m_{\mathrm t}}\right)^{\zeta^{\mathrm t}},
\\
&\beta^{\mathrm{n},r}
=\left(\frac{c}{4\pi m_0\Omega^{\mathrm{n},r}}\right)^2
\left(\frac{m_0}{m_{\mathrm n}}\right)^{\zeta^{\mathrm n}}.
\end{align}}In the above expressions, $m_0$ is the reference distance for path loss, $m_j$ is the user-to-network distance, and $\zeta^j$ is the  path loss exponent. Further, $\bm b^{j,r}$ denotes the effective array-response vector of network $j$ in direction $r$. To characterize the link quality for each possible serving network, we consider the \cgls{dl} and \cgls{ul} transmissions between network $j$ and the user. For these transmissions, network $j$ employs the unit-norm \cgls{dl} precoder $\bm w^j$ and \cgls{ul} combiner $\bm v^j$. We assume that only one network serves the user in each transmission direction. Therefore, $p^{\mathrm{dl}}$ denotes the transmit power of the selected \cgls{tn} or \cgls{ntn} transmitter, subject to its corresponding power limit, while $p^{\mathrm{ul}}$ denotes the user's transmit power, regardless of the selected serving network.

We consider a single-user, noise-limited system, where interference from other transmissions is neglected. The receiver noise is modeled as additive white Gaussian noise with variance $\sigma^2$. Under these assumptions, the \cglspl{snr} for the \cgls{dl} and \cgls{ul}, assuming that the user is served by network $j\in\{\mathrm{t,n}\}$ in the corresponding direction $r\in\{\mathrm{dl,ul}\}$, are given by
{\small
\begin{align}
\gamma^{\mathrm{t,dl}}(\Omega)
&=\frac{p^{\mathrm{dl}}\left|(\bm h^{\mathrm{t,dl}}(\Omega))^T\bm w^{\mathrm t}\right|^2}{\sigma^2},
\gamma^{\mathrm{n,dl}}
=\frac{p^{\mathrm{dl}}\left|(\bm h^{\mathrm{n,dl}})^T\bm w^{\mathrm n}\right|^2}{\sigma^2},
\\
\gamma^{\mathrm{t,ul}}(\Omega)
&=\frac{p^{\mathrm{ul}}\left|(\bm v^{\mathrm t})^T\bm h^{\mathrm{t,ul}}(\Omega)\right|^2}{\sigma^2},
\gamma^{\mathrm{n,ul}}=\frac{p^{\mathrm{ul}}\left|(\bm v^{\mathrm n})^T\bm h^{\mathrm{n,ul}}\right|^2}{\sigma^2}.
\end{align}}Using the above \cgls{snr} expressions, the achievable rates for the \cgls{tn} and \cgls{ntn} in each transmission direction are given by
{\small\begin{align}
R^{\mathrm{t},r}
&=\alpha^r B^{\mathrm t}\log_2\!\left(1+\gamma^{\mathrm{t},r}(\Omega^{\mathrm t})\right),
\label{eq:tn_rate}
\\
R^{\mathrm{n},r}
&=B^{\mathrm{n},r}\log_2\!\left(1+\gamma^{\mathrm{n},r}\right),
\qquad r\in\{\mathrm{dl,ul}\}.
\label{eq:ntn_rate}
\end{align}}For a direction remaining with the \cgls{tn} in  split region, the maximum possible rate available after migrating to the corresponding \cgls{ntn} carrier is
{\small \begin{align}
\overline R_{\mathrm{mig}}^{\mathrm{t},r}
=B^{\mathrm{n},r}\log_2\!\left(1+\gamma^{\mathrm{t},r}(\Omega^{\mathrm{n},r})\right).
\label{eq:migration_rate}
\end{align}}The rate-preserving migration assumption  as stated before, therefore requires feasibility condition: $\overline R_{\mathrm{mig}}^{\mathrm{t},r}\geq R^{\mathrm{t},r}$.\footnote{The scheduler can allocate the fraction $R^{\mathrm{t},r}/\overline R_{\mathrm{mig}}^{\mathrm{t},r}\leq1$ of the additional \cgls{ntn} resource, so that the migrated direction continues to deliver $R^{\mathrm{t},r}$.} With this system model, we now describe the general problem formulation and corresponding solution next.

\section{Problem Formulation and Its Solution}

\subsection{Problem Formulation}

We consider a scenario where a user initially served by the \cgls{tn} and gradually moving away from its coverage region, while \cgls{ntn} connectivity remains available throughout the transition. As the terrestrial link degrades, the \cgls{ntn} provides an alternative serving option. However, satellite service may incur an additional cost due to, e.g., satellite resource consumption or service charges. We capture this additional cost through a normalized penalty parameter $\mu \in [0, 1)$.

Therefore, at each user location, our objective is to determine independently whether the \cgls{dl} and \cgls{ul} should be served by the \cgls{tn} or \cgls{ntn}.
Accordingly, we formulate{\small
\begin{subequations}\label{eq:6}
\begin{align}
&\underset{\substack{p^{\mathrm{dl}},p^{\mathrm{ul}},d^{\mathrm t},d^{\mathrm n},u^{\mathrm t},u^{\mathrm n}}}{\max}
\quad d^{\mathrm t}R^{\mathrm{t,dl}}+(1-\mu)d^{\mathrm n}R^{\mathrm{n,dl}} \nonumber
\\
&\hspace{100pt} +u^{\mathrm t}R^{\mathrm{t,ul}}+(1-\mu)u^{\mathrm n}R^{\mathrm{n,ul}}
\label{eq:6a}\\
&\hspace{30pt}\mathrm{s.t.}, \hspace{38pt} d^{\mathrm t}+d^{\mathrm n}=1,
\label{eq:6b}\\
&\hspace{85pt}u^{\mathrm t}+u^{\mathrm n}=1,
\label{eq:6c}\\
&\hspace{85pt}0\leq p^{\mathrm{dl}}\leq d^{\mathrm t}p_{\max}^{\mathrm t}+d^{\mathrm n}p_{\max}^{\mathrm n},
\label{eq:6d}\\
&\hspace{85pt}0\leq p^{\mathrm{ul}}\leq p_{\max}^{\mathrm{ue}},
\label{eq:6e}\\
&\hspace{85pt}d^{\mathrm t},d^{\mathrm n},u^{\mathrm t},u^{\mathrm n}\in\{0,1\}.
\label{eq:6f}
\end{align}
\end{subequations}}The objective in \eqref{eq:6a} maximizes the aggregate \cgls{dl} and \cgls{ul} rates while penalizing the rate served by the satellite. Constraints \eqref{eq:6b} and \eqref{eq:6c} ensure a single serving network in each transmission direction, thereby allowing both possible split regions, as illustrated in Fig. \ref{fig:1}. Constraint \eqref{eq:6d} limits the \cgls{dl} transmit power according to the selected network, while \eqref{eq:6e} limits the user \cgls{ul} transmit power. Finally,  \eqref{eq:6f} denotes the binary nature of the association variables.

\subsection{Solution }

Problem~\eqref{eq:6} contains continuous power variables and binary association variables. However, under the rate-preserving migration assumption, the rate of \gls{dl} and \gls{ul} terms in the objective can be optimized independently. This leads to the following solution:
\begin{proposition}
	\label{prop:1}
	The solution to problem~\eqref{eq:6} is
	\begin{align}
		p^{\mathrm{dl}\star}
		&=
		d^{\mathrm t\star}p_{\max}^{\mathrm t}
		+
		(1-d^{\mathrm t\star})p_{\max}^{\mathrm n},
		\label{eq:pdl_opt}\\
		p^{\mathrm{ul}\star}
		&=
		p_{\max}^{\mathrm{ue}},
		\label{eq:pul_opt}
	\end{align}
	with the \gls{dl} and \gls{ul} associations obtained as
	\begin{align}
		d^{\mathrm t\star}
		&=
		\begin{cases}
			1, & R^{\mathrm{t,dl}}
			\geq (1-\mu)R^{\mathrm{n,dl}},\\
			0, & \text{otherwise},
		\end{cases}
		\label{eq:9}\\
		u^{\mathrm t\star}
		&=
		\begin{cases}
			1, & R^{\mathrm{t,ul}}
			\geq (1-\mu)R^{\mathrm{n,ul}},\\
			0, & \text{otherwise}.
		\end{cases}
		\label{eq:10}
	\end{align}
	The remaining association variables follow as
	$d^{\mathrm n\star}=1-d^{\mathrm t\star}$ and
	$u^{\mathrm n\star}=1-u^{\mathrm t\star}$. Further, the rates in
	\eqref{eq:9}--\eqref{eq:10}
	 are evaluated at the corresponding
	optimal transmit powers.
\end{proposition}

\begin{IEEEproof}
	See Appendix~\ref{append:a}.
\end{IEEEproof}

Proposition~\ref{prop:1} shows that the optimal association rule reduces to an independent comparison between the \gls{tn} rate and the penalized \gls{ntn} rate in each transmission direction. Hence, either the \gls{dl} or the \gls{ul} can transition first at the beginning of the split region depending on its corresponding link conditions and \gls{ntn} usage penalty.

\section{The Split Region}

The above formulation permits the \cgls{dl} and \cgls{ul} to associate independently with either the \cgls{tn} or the \cgls{ntn}, and Proposition~\ref{prop:1} provides the corresponding association rule. Hence, as the user moves away from the \cgls{tn}, the two transmission directions need not change their serving networks at the same distance. We denote the distance from the \cgls{tn} at which direction $r\in\{\mathrm{dl,ul}\}$ changes its serving network, from \cgls{tn} to \cgls{ntn}, as the corresponding \emph{handover boundary}. We further define the interval between \cgls{ul} and \cgls{dl} handover boundaries as the {split region}. To characterize the split region, we first derive the handover boundaries for the \cgls{ul} and \cgls{dl}.

\subsection{Handover Boundaries}

Let $m_{\mathrm{ho}}^{r}$, $r\in\{\mathrm{dl,ul}\}$, denote the
distance from the \cgls{tn} at which direction $r$ changes its serving
network. We assume that the variation of the \cgls{ntn} link over the
considered transition interval is negligible, such that
$R^{\mathrm{n},r}$ is approximately constant with respect to the
terrestrial distance $m$. Therefore, from Proposition~\ref{prop:1}, the handover
boundary satisfies
{\small \begin{align}
	R^{\mathrm{t},r}(m_{\mathrm{ho}}^{r})
	=(1-\mu)R^{\mathrm{n},r}.
	\label{eq:ho_condition}
\end{align}}Now, using \eqref{eq:tn_rate}, we can write the \cgls{tn} rate as
{\small \begin{align}
	R^{\mathrm{t},r}(m)
	=\alpha^rB^{\mathrm t}\log_2\!\left(
	1+\frac{p^{r\dagger}\kappa^{\mathrm{t},r}}{\sigma^2}
	\left(\frac{m_0}{m}\right)^{\zeta^{\mathrm t}}
	\right),
\end{align}}where $p^{\mathrm{dl}\dagger}=p_{\max}^{\mathrm t}$,
$p^{\mathrm{ul}\dagger}=p_{\max}^{\mathrm{ue}}$, and \textit{effective terrestrial link gain at the reference distance} is
{\small\begin{subequations}
	\begin{align}
		\kappa^{\mathrm{t,dl}}
		&=\left(\frac{c}{4\pi m_0\Omega^{\mathrm t}}\right)^2
		\left|(\bm b^{\mathrm{t,dl}})^T\bm w^{\mathrm t}\right|^2,\\
		\kappa^{\mathrm{t,ul}}
		&=\left(\frac{c}{4\pi m_0\Omega^{\mathrm t}}\right)^2
		\left|(\bm v^{\mathrm t})^T\bm b^{\mathrm{t,ul}}\right|^2.
	\end{align}
\end{subequations}}We also introduce \emph{normalized \cgls{ntn} rate} \cgls{wrt} the effective directional \cgls{tn} resource as
{\small \begin{align}
	\rho^r=\frac{R^{\mathrm{n},r}}{\alpha^rB^{\mathrm t}}, \quad r\in\{\mathrm{dl,ul}\}.
\end{align}}This leads to a compact representation of the handover boundary by manipulating \eqref{eq:ho_condition} as
{\small\begin{align}
	m_{\mathrm{ho}}^{r}
	=m_0\left(
	\frac{p^{r\dagger}\kappa^{\mathrm{t},r}}
	{\sigma^2\left(2^{(1-\mu)\rho^r}-1\right)}
	\right)^{1/\zeta^{\mathrm t}},
	\quad r\in\{\mathrm{dl,ul}\}.
	\label{eq:12}
\end{align}}

Equation~\eqref{eq:12} directly reveals how the handover boundary varies with the \cgls{ntn} usage penalty and the normalized \cgls{ntn} rate, which is described in the following:
\begin{proposition}
	\label{prop:2}
	For each $r\in\{\mathrm{dl,ul}\}$, $m_{\mathrm{ho}}^r$ is strictly
	increasing in $\mu\in[0,1)$ for fixed $\rho^r>0$, and strictly
	decreasing in $\rho^r>0$ for fixed $\mu\in[0,1)$.
\end{proposition}
\begin{IEEEproof}
	See Appendix~\ref{append:b}.
\end{IEEEproof}

Thus, increasing the \cgls{ntn} usage penalty $\mu $ shifts the handover
boundary away from the \cgls{tn}, whereas increasing the normalized
\cgls{ntn} rate $\rho^r$ shifts direction $r\in\{\mathrm{dl,ul}\}$ toward the \cgls{tn}. Consequently, the
\cgls{ul} and \cgls{dl} can exhibit different handover boundaries due
to their different effective resources, transmit powers,
link gains, and provided \cgls{ntn} rates.
\vspace{-12pt}

\subsection{Split Region and the Transition Order}

To capture both the separation and ordering of  two handover
boundaries, we define the \emph{signed split region width} as {\small \begin{align}
	\Delta_{\mathrm{split}}
	=m_{\mathrm{ho}}^{\mathrm{ul}}
	-m_{\mathrm{ho}}^{\mathrm{dl}}.
	\label{eq:11}
\end{align}}Accordingly, $|\Delta_{\mathrm{split}}|$ determines the spatial extent of the split region, while its sign indicates whether the \cgls{ul} or \cgls{dl} transitions first to the \cgls{ntn} as the user moves away from the \cgls{tn}.

To identify this order directly from the system parameters, we rewrite
\eqref{eq:12} by collecting the terms that determine the \cgls{ntn} handover preference. Based on this, we define the \emph{\cgls{ntn} handover pressure in direction $r$} as
{\small \begin{align}
	\chi^r
	=\frac{2^{(1-\mu)\rho^r}-1}
	{p^{r\dagger}\kappa^{\mathrm{t},r}},
	\qquad r\in\{\mathrm{dl,ul}\}.
	\label{eq:chi}
\end{align}}Now, \eqref{eq:12} can be expressed as
{\small \begin{align}
	m_{\mathrm{ho}}^r
	=m_0\left(\frac{1}{\sigma^2\chi^r}\right)^{1/\zeta^{\mathrm t}}.
	\label{eq:mho_chi}
\end{align}}Thus, a larger $\chi^r$ corresponds to an earlier transition of
direction $r$ to the \cgls{ntn}. Substituting
\eqref{eq:mho_chi} into \eqref{eq:11} gives
{\small \begin{align}
	\Delta_{\mathrm{split}}
	=
	\frac{m_0}{(\sigma^2)^{1/\zeta^{\mathrm t}}}
	\left[
	(\chi^{\mathrm{ul}})^{-1/\zeta^{\mathrm t}}
	-
	(\chi^{\mathrm{dl}})^{-1/\zeta^{\mathrm t}}
	\right],
	\label{eq:delta_chi}
\end{align}}which directly gives the transition order.

The signed split region width satisfies
{\small \begin{align}
	\Delta_{\mathrm{split}}
	\begin{cases}
		>0, & \chi^{\mathrm{dl}}>\chi^{\mathrm{ul}},\\
		=0, & \chi^{\mathrm{dl}}=\chi^{\mathrm{ul}},\\
		<0, & \chi^{\mathrm{dl}}<\chi^{\mathrm{ul}}.
	\end{cases}
\end{align}}Consequently, the \cgls{dl} transitions first when
$\chi^{\mathrm{dl}}>\chi^{\mathrm{ul}}$, whereas the \cgls{ul}
transitions first when $\chi^{\mathrm{ul}}>\chi^{\mathrm{dl}}$.
For $\chi^{\mathrm{dl}}=\chi^{\mathrm{ul}}$, both directions have the
same handover boundary and no split region arises.

Therefore, the \textit{relative \cgls{ntn} handover pressure} $\chi^{\mathrm{dl}}/\chi^{\mathrm{ul}}$ determines the
transition order, while $|\Delta_{\mathrm{split}}|$ quantifies the
distance over which the split region exists. From this, we observe that $\chi^r$ jointly captures the normalized \cgls{ntn} rate, the \cgls{ntn} usage penalty, and the \cgls{tn} link strength, thereby providing a simple criterion for direction-dependent partial handover.

\pgfplotsset{table/search path={figures}}

\begin{figure}[t]
	\centering
	{\footnotesize
	\begin{tikzpicture}

		\pgfmathsetmacro{\mDL}{7.6338779}
		\pgfmathsetmacro{\mUL}{19.223404}

		\begin{axis}[
			ieee axis,
			width=1\linewidth, height=0.3\linewidth,
			xmin=1, xmax=40.0,
			ymin=-0.15, ymax=1.15,
			ytick={0,1}, yticklabels={TN,NTN},
			xlabel={Distance $m$ (km)},
			legend columns=2,
			legend image post style={sharp plot},
			legend style={
				at={(0.985,0.5)},
				anchor=east,
				/tikz/every even column/.append style={column sep=5pt}
			},
			]

			\addplot[curve red, const plot,
			mark indices={161,274,333,373,404,428,449,467}]
			table[col sep=comma, x=m_km, y=a_dl] {../data/fig1_association_vs_distance.txt};
			\addlegendentry{DL}

			\addplot[curve blue, const plot, dashed,
			mark indices={230,307,355,389,417,439,458}]
			table[col sep=comma, x=m_km, y=a_ul] {../data/fig1_association_vs_distance.txt};
			\addlegendentry{UL}

%

			\node[anchor=north, font=\footnotesize, mydarkred]
			at (axis cs:\mDL,-0.13) {$m_{\mathrm{ho}}^{\mathrm{dl}}$};

			\node[anchor=north, font=\footnotesize, myblue]
			at (axis cs:\mUL,-0.13) {$m_{\mathrm{ho}}^{\mathrm{ul}}$};

			\draw[<->, >=Latex, black, line width=0.6pt]
			(axis cs:\mDL,0.30) --
			node[midway, fill=white, inner sep=1pt, font=\footnotesize]
			{$\Delta_{\mathrm{split}}$}
			(axis cs:\mUL,0.30);

			\node[align=center, font=\footnotesize]
			at (axis cs:{(\mDL+\mUL)/2},0.68) {split region};

		\end{axis}
	\end{tikzpicture}
}
	\caption{UL/DL association vs.\ distance $m$ at $\mu=0.8$, $\rho^{\mathrm{dl}}=0.1$, $\rho^{\mathrm{ul}}=0.01$.}
	\label{fig:results-1}
	\vspace{-10pt}
\end{figure}
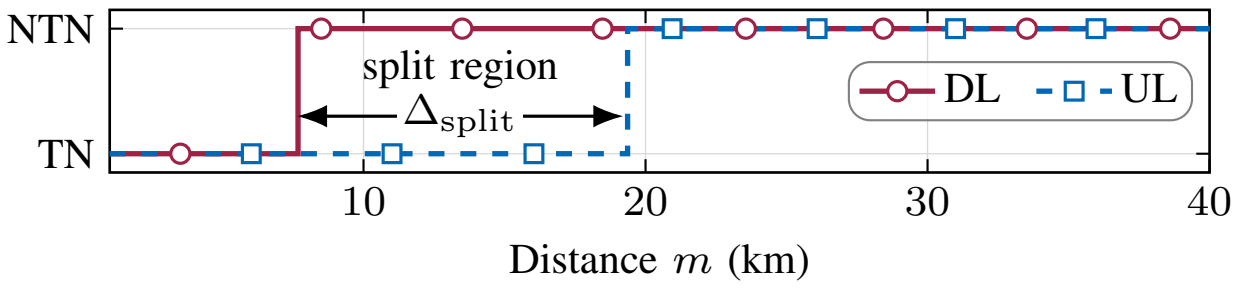
\begin{figure}[t]
	\centering
	{\footnotesize\begin{tikzpicture}[yscale=1]
\begin{groupplot}[
    ieee axis,
    group style={group size=2 by 1, horizontal sep=1.7cm},
    width=0.5\linewidth, height=0.5\linewidth,
    ymin = -1, ymax = 35,
    xlabel={NTN penalty $\mu$},
    legend style={
    	at={(0.03,0.97)},      
    	anchor=north west,     
    },
    ]
    \nextgroupplot[ylabel={\shortstack{$m^{\mathrm{dl}}_{\mathrm{ho}}$ (km)}}]
        \addplot[curve red, mark repeat=60, mark phase=46] table[col sep=comma, x=mu, y=m_dl_dagger_km_rho0p1] {../data/fig2_mu_sweep.txt};
        \addlegendentry{$\rho^{\mathrm{dl}}=0.1$}
        \addplot[curve blue, mark repeat=60, mark phase=1] table[col sep=comma, x=mu, y=m_dl_dagger_km_rho1] {../data/fig2_mu_sweep.txt};
        \addlegendentry{$\rho^{\mathrm{dl}}=1$}
        \addplot[curve green, mark repeat=60, mark phase=16] table[col sep=comma, x=mu, y=m_dl_dagger_km_rho10] {../data/fig2_mu_sweep.txt};
        \addlegendentry{$\rho^{\mathrm{dl}}=10$}
        \addplot[curve ref, mark repeat=60, mark phase=31] table[col sep=comma, x=mu, y=m_ul_dagger_km_reference] {../data/fig2_mu_sweep.txt};
        \addlegendentry{$m^{\mathrm{ul}}_{\mathrm{ho}}, \rho^{\mathrm{ul}}=1$}
    \nextgroupplot[ylabel={\shortstack{$m^{\mathrm{ul}}_{\mathrm{ho}}$ (km)}}]
        \addplot[curve red, mark repeat=60, mark phase=46] table[col sep=comma, x=mu, y=m_ul_dagger_km_rho0p1] {../data/fig2_mu_sweep.txt};
        \addlegendentry{$\rho^{\mathrm{ul}}=0.1$}
        \addplot[curve blue, mark repeat=60, mark phase=1] table[col sep=comma, x=mu, y=m_ul_dagger_km_rho1] {../data/fig2_mu_sweep.txt};
        \addlegendentry{$\rho^{\mathrm{ul}}=1$}
        \addplot[curve green, mark repeat=60, mark phase=16] table[col sep=comma, x=mu, y=m_ul_dagger_km_rho10] {../data/fig2_mu_sweep.txt};
        \addlegendentry{$\rho^{\mathrm{ul}}=10$}
        \addplot[curve ref, mark repeat=60, mark phase=31] table[col sep=comma, x=mu, y=m_dl_dagger_km_reference] {../data/fig2_mu_sweep.txt};
        \addlegendentry{$m^{\mathrm{dl}}_{\mathrm{ho}}, \rho^{\mathrm{dl}}=1$}
\end{groupplot}
\end{tikzpicture}}
\vspace{-10pt}
	\caption{Handover boundaries w.r.t. NTN penalty: (left) DL handover boundary $m^{\mathrm{dl}}_{\mathrm{ho}}$ vs.\ penalty $\mu$, (right)  UL handover boundary $m^{\mathrm{ul}}_{\mathrm{ho}}$ vs.\ penalty $\mu$.}
	\label{fig:results-2}
\end{figure}
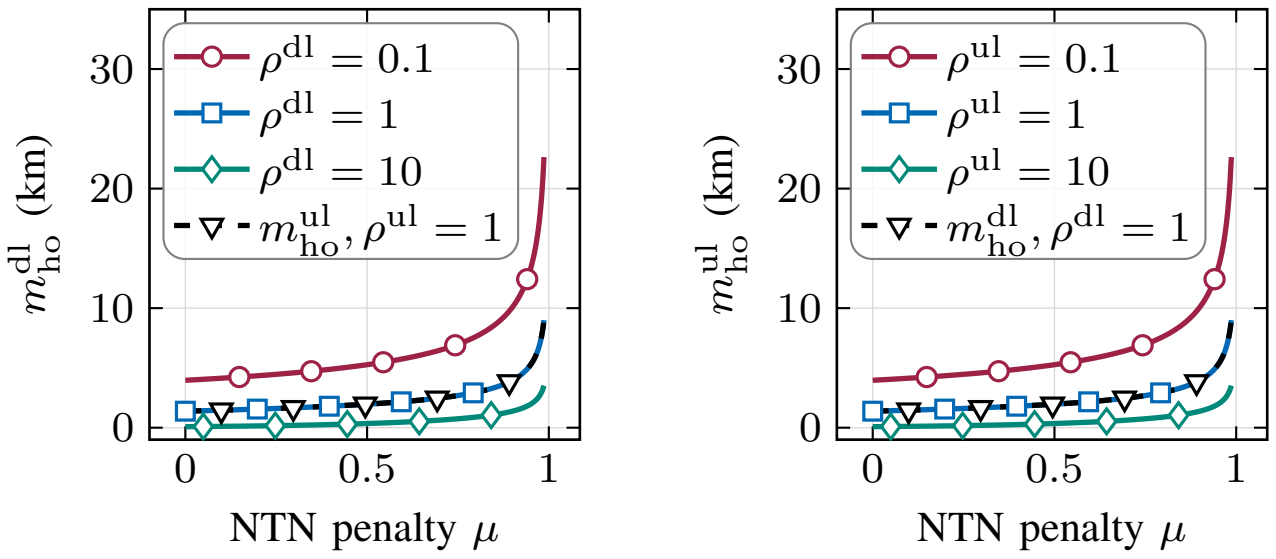
\begin{figure}[t]
	\centering
	{\footnotesize\begin{tikzpicture}[yscale=1]
\begin{axis}[
    ieee axis,
    width=.93\linewidth, height=0.45\linewidth,
    xmode=log,
    xlabel={Relative NTN handover pressure $\chi^{\mathrm{dl}}/\chi^{\mathrm{ul}}$},
    ylabel={Signed split\\ region width\\$\Delta_{\mathrm{split}}$ (km)},
    ylabel style={align=center},
    xmin=0.1, xmax=100,
    grid=both,
    legend columns=2,
    legend style={
 	at={(0.35,0.5)},      
 	anchor=north west,    
 	/tikz/every even column/.append style={column sep=5pt},
    },
    ]
    \draw[black!45, dashed, line width=0.5pt] ({axis cs:0,0}-|{rel axis cs:0,0}) -- ({axis cs:0,0}-|{rel axis cs:1,0}); 
    \draw[black!45, dashed, line width=0.5pt] ({axis cs:1,0}|-{rel axis cs:0,0}) -- ({axis cs:1,0}|-{rel axis cs:0,1}); 
    \addplot[curve orange, mark repeat=50, mark phase=32] table[col sep=comma, x=chi_ratio, y=delta_split_km_rho0p01] {../data/fig3_delta_split_vs_chi_ratio.txt};
    \addlegendentry{$\rho^{\mathrm{ul}}=0.01$}
    \addplot[curve red, mark repeat=50, mark phase=44] table[col sep=comma, x=chi_ratio, y=delta_split_km_rho0p1] {../data/fig3_delta_split_vs_chi_ratio.txt};
    \addlegendentry{$\rho^{\mathrm{ul}}=0.1$}
    \addplot[curve blue, mark repeat=50, mark phase=57] table[col sep=comma, x=chi_ratio, y=delta_split_km_rho1] {../data/fig3_delta_split_vs_chi_ratio.txt};
    \addlegendentry{$\rho^{\mathrm{ul}}=1$}
    \addplot[curve green, mark repeat=50, mark phase=69] table[col sep=comma, x=chi_ratio, y=delta_split_km_rho10] {../data/fig3_delta_split_vs_chi_ratio.txt};
    \addlegendentry{$\rho^{\mathrm{ul}}=10$}
\end{axis}
\end{tikzpicture}
\vspace{-10pt}}
	\caption{$\Delta_{\mathrm{split}}$ vs.\ $\chi^{\mathrm{dl}}/\chi^{\mathrm{ul}}$ at $\mu=0.1$, for $\rho^{\mathrm{ul}}\in\{0.01,0.1,1,10\}$.}
	\label{fig:results-3}
	\vspace{-10pt}
\end{figure}
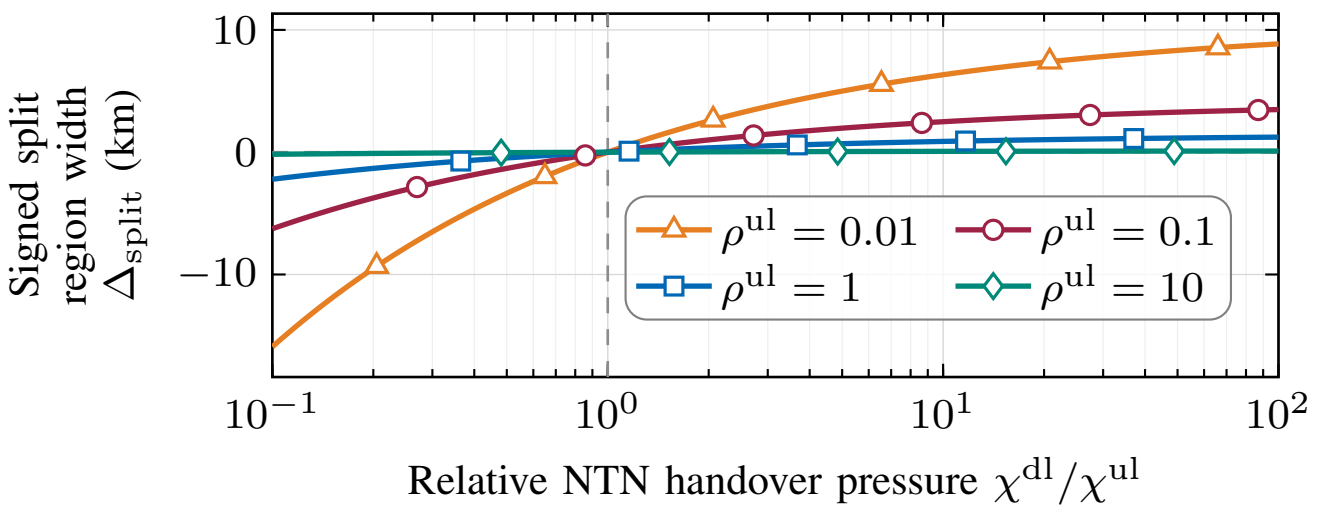
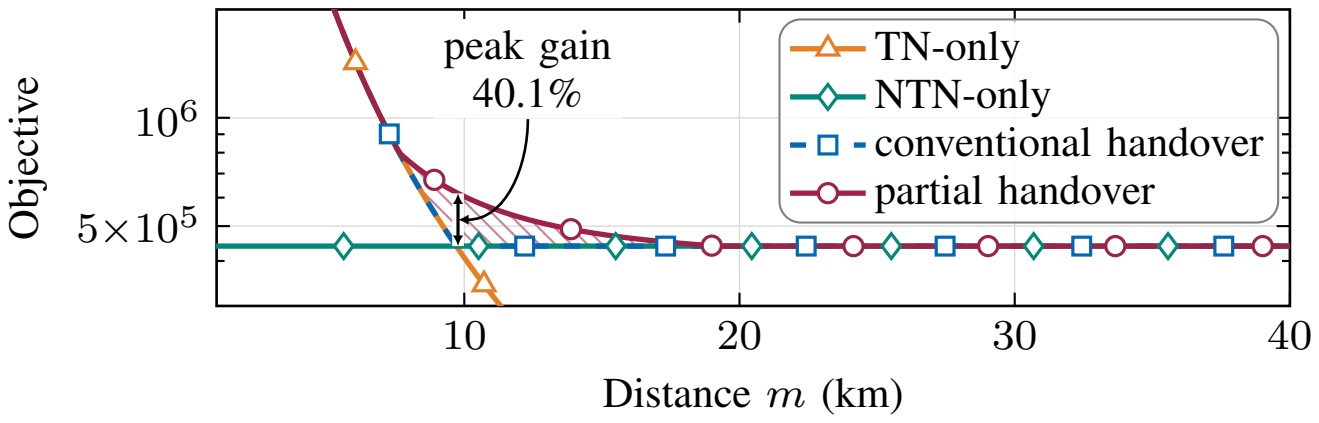
\begin{figure}[t]
	\centering
{\footnotesize
	\begin{tikzpicture}

		\begin{axis}[
			ieee axis,
			width=\linewidth-5pt,  
			height=0.4\linewidth,
			ymode=log,
			xmin=1,
			xmax=40,
			ymin=3e5,   
			ymax=2e6,
			ytick={5e5,1e6},
			yticklabels={$5{\times}10^{5}$, $10^{6}$},
			minor ytick={4e5,6e5,7e5,8e5,9e5},
			xlabel={Distance $m$ (km)},
			ylabel={Objective},
			legend style={
				at={(0.99,0.97)},
				anchor=north east,
			},
			]

			\addplot[
			draw=none,
			forget plot,
			name path=bestbaseline
			]
			table[
			col sep=comma,
			x=m_km,
			y expr={
				max(
				\thisrow{f0_tn_only},
				max(
				\thisrow{f0_ntn_only},
				\thisrow{f0_full_handover}
				)
				)
			}
			]
			{../data/fig4_objective_vs_distance.txt};

			\addplot[
			draw=none,
			forget plot,
			name path=proposedpath
			]
			table[
			col sep=comma,
			x=m_km,
			y=f0_proposed
			]
			{../data/fig4_objective_vs_distance.txt};

			\addplot[
			draw=none,
			forget plot,
			pattern=north west lines,
			pattern color=mydarkred!55
			]
			fill between[
			of=proposedpath and bestbaseline
			];


			\addplot[
			curve orange,
			mark indices={8,39}
			]
			table[
			col sep=comma,
			x=m_km,
			y=f0_tn_only
			]
			{../data/fig4_objective_vs_distance.txt};
			\addlegendentry{TN-only}

			\addplot[
			curve green,
			mark indices={94,128,149,164,176,186,194}
			]
			table[
			col sep=comma,
			x=m_km,
			y=f0_ntn_only
			]
			{../data/fig4_objective_vs_distance.txt};
			\addlegendentry{NTN-only}

			\addplot[
			curve blue,
			dashed,
			mark indices={18,46,65,79,90,99,107}
			]
			table[
			col sep=comma,
			x=m_km,
			y=f0_full_handover
			]
			{../data/fig4_objective_vs_distance.txt};
			\addlegendentry{conventional handover}

			\addplot[
			curve red,
			mark indices={29,53,70,83,93,101,109}
			]
			table[
			col sep=comma,
			x=m_km,
			y=f0_proposed
			]
			{../data/fig4_objective_vs_distance.txt};
			\addlegendentry{partial handover}


			\path[name path=peakline]
			(axis cs:9.7719213,2e5) --
			(axis cs:9.7719213,2e6);

			\path[name intersections={of=peakline and proposedpath,by=peakProposed}];
			\path[name intersections={of=peakline and bestbaseline,by=peakBaseline}];

			\draw[white, line width=2.2pt] (peakBaseline) -- (peakProposed);
			\draw[
			{Latex[length=2pt,width=2pt]}-{Latex[length=2pt,width=2pt]},
			line width=0.6pt
			]
			(peakBaseline) -- (peakProposed);
			\coordinate (peakGap) at ($(peakBaseline)!0.5!(peakProposed)$);

			\node[
			font=\footnotesize,
			align=center,
			anchor=north,
			fill=white,
			inner sep=2pt
			]
			(peaklabel)
			at (axis description cs:0.29,0.97)
			{peak gain\\{40.1\%}};

			\draw[
			-{Latex[length=2pt,width=2pt]},
			line width=0.5pt
			]
			(peaklabel.south) to[out=-90,in=0] (peakGap);

		\end{axis}

	\end{tikzpicture}
	\vspace{-20pt}
}
	\caption{Objective vs.\ distance $m$ for four policies at $\mu=0.8$.}
	\label{fig:results-4}
\end{figure}

\section{Results}
\label{sec:results}

The closed-form solution  and analytical insights developed in the previous sections are evaluated using representative practical system parameters. We consider the reference distance and terrestrial path loss exponent as $m_0=1$~m and $\zeta^{\mathrm{t}}=2.5$, respectively. The terrestrial network operates in \gls{tdd} on a FR1 carrier $\Omega^{\mathrm{t}}=2.0$~GHz with bandwidth $B^{\mathrm{t}}=40$~MHz and equal time fractions $\alpha^{\mathrm{dl}}=\alpha^{\mathrm{ul}}=0.5$, yielding effective directional resources $\alpha^{\mathrm{dl}}B^{\mathrm{t}}=\alpha^{\mathrm{ul}}B^{\mathrm{t}}=20$~MHz. The computed effective terrestrial link gain at the reference distance is $\kappa^{\mathrm{t,dl}}=\kappa^{\mathrm{t,ul}}=1.138344\times10^{-3}$. In obtaining these coefficients, the transmit and receive beamforming gains are modeled as $(\bm b^{\mathrm{t,dl}})^{T}\bm w^{\mathrm{t}}=(\bm v^{\mathrm{t}})^{T}\bm b^{\mathrm{t,ul}}=\sqrt{N^{\mathrm{t}}}$, with $N^{\mathrm{t}}=8$. Different values of $\kappa^{\mathrm{t,dl}}$ and $\kappa^{\mathrm{t,ul}}$ only change the scaling of the results and do not affect the analytical trends or the insights presented. The maximum transmit powers of the terrestrial transmitter and the user are set to $p_{\max}^{\mathrm{t}}=p_{\max}^{\mathrm{ue}}=10$ dBm. Thermal noise is computed as $\sigma^2=k_{\mathrm B}T B^{\mathrm{t}}=1.601553\times10^{-13}$~W at $T=290$~K, where $k_{\mathrm B}$ is Boltzmann constant. The parameters $\rho^{\mathrm{dl}}$, $\rho^{\mathrm{ul}}$, and $\mu$ are fixed or varied in the following, as specified for each result.

Fig.~\ref{fig:results-1} shows the distance-dependent transition of the \cgls{dl} and \cgls{ul}, with $\mu=0.8$, $\rho^{\mathrm{dl}}=0.1$, and $\rho^{\mathrm{ul}}=0.01$.
The \cgls{dl} transitions from \cgls{tn} to \cgls{ntn} at $m^{\mathrm{dl}}_{\mathrm{ho}}=7.63$~km, whereas the \cgls{ul} transitions at $m^{\mathrm{ul}}_{\mathrm{ho}}=19.22$~km. Thus, the two directions do not transition simultaneously, resulting in a split region of width $\Delta_{\mathrm{split}}=11.59$~km. These transition points are obtained independently for each distances using the criteria of \eqref{eq:9} and \eqref{eq:10}. The result demonstrates that the \cgls{dl} and \cgls{ul} transition boundaries can occur at substantially at different distances, motivating the investigation of the parameters that determine $m^{\mathrm{dl}}_{\mathrm{ho}}$ and $m^{\mathrm{ul}}_{\mathrm{ho}}$.

Fig.~\ref{fig:results-2} shows the transition distance $m^{r}_{\mathrm{ho}}$ as a function of $\mu$. The left (\cgls{dl}) subfigure varies $\rho^{\mathrm{dl}}\in \{0.1,1,10\}$ while keeping $\rho^{\mathrm{ul}}=1$ as the reference (dashed curve). The right (\cgls{ul}) subfigure follows the same setup by varying $\rho^{\mathrm{ul}}\in \{0.1,1,10\}$, with $\rho^{\mathrm{dl}}=1$ fixed as the reference. In both subfigures, $m^{r}_{\mathrm{ho}}$ increases with $\mu$ and decreases with the corresponding $\rho^r$, consistent with the monotonicity established in Proposition~\ref{prop:2}. Moreover, the $\rho^r=1$ curve in each subfigure coincides with the opposite-direction reference because the common carrier, equal powers, and equal beamforming gains give identical directional boundaries at equal $\rho^r$. The other curves do not cross the reference over the considered range of $\mu$; the ordering with respect to $\rho^r$ is therefore preserved throughout. Since $\mu$ and $\rho^r$ jointly determine each transition boundary, their combined effect on the split region is examined next.

Fig.~\ref{fig:results-3} shows the signed split region width, $\Delta_{\mathrm{split}}=m^{\mathrm{ul}}_{\mathrm{ho}}-m^{\mathrm{dl}}_{\mathrm{ho}}$, as a function of the ratio $\chi^{\mathrm{dl}}/\chi^{\mathrm{ul}}$ for fixed $\mu=0.1$. All four curves cross $\Delta_{\mathrm{split}}=0$ at $\chi^{\mathrm{dl}}/\chi^{\mathrm{ul}}=1$, independent of $\rho^{\mathrm{ul}}$. Thus, the ratio $\chi^{\mathrm{dl}}/\chi^{\mathrm{ul}}$ determines the sign of $\Delta_{\mathrm{split}}$, and hence which direction transitions first. However, the magnitude of $\Delta_{\mathrm{split}}$ varies substantially across the curves for the same $\chi^{\mathrm{dl}}/\chi^{\mathrm{ul}}$, for different values of $\rho^{\mathrm{ul}}$ and $\rho^{\mathrm{dl}}$. Therefore, while $\chi^{\mathrm{dl}}/\chi^{\mathrm{ul}}$ determines the existence and direction of the split region, its width is additionally governed by the individual values of $\rho^{\mathrm{dl}}$ and $\rho^{\mathrm{ul}}$.

Finally, Fig.~\ref{fig:results-4} shows the objective against distance $m$ at $\mu=0.8$ for four policies: \cgls{tn}-only, \cgls{ntn}-only, conventional (joint \cgls{dl}/\cgls{ul}) handover, and the proposed decoupled partial handover. The figures shows objective value for the scenario described in Fig.~\ref{fig:results-1}. The proposed partial handover's peak relative gain over \sm{conventional handover} is $40.1\%$, attained at $m=9.77$~km. This result demonstrates the objective benefit of decoupling the \cgls{dl} and \cgls{ul} decisions: in the split region, we get measurable improvement in the system objective over \sm{conventional handover}.

\section{Conclusions}

We propose a partial handover framework for integrated \cgls{tn}-\cgls{ntn} systems, where the \cgls{ul} and \cgls{dl} are allowed to transition independently between the two networks. By deriving the optimal association rules and the corresponding handover boundaries in closed form, we show that neither a joint handover nor a fixed transition order is necessarily optimal. The analysis reveals that the location and extent of the split region depend on the directional link conditions, available resources, and \cgls{ntn} usage cost. Furthermore, the scalar quantity relative \cgls{ntn} handover pressure provides a simple criterion for determining whether the two directions should decouple and, if so, which direction should transition first. Numerical results demonstrate an objective gain of up to $40.1\%$ over \sm{conventional handover} in the considered scenario. These findings provide an analytical basis for designing direction-dependent handover mechanisms in integrated \cgls{tn}-\cgls{ntn} systems.

\appendices

\section{Proof of Proposition~1}
\label{append:a}

Under the rate-preserving migration, the objective in \eqref{eq:6a} separates into independent \cgls{dl} and \cgls{ul} terms. The corresponding constraints are also separable in the two directions. Since each rate is increasing in its transmit power, the optimal powers are attained at their upper bounds. Hence,
{\small \begin{align*}
	p^{\mathrm{dl}\star}
	&=
	d^{\mathrm t\star}p_{\max}^{\mathrm t}
	+d^{\mathrm n\star}p_{\max}^{\mathrm n},\\
	p^{\mathrm{ul}\star}
	&=p_{\max}^{\mathrm{ue}}.
\end{align*}}The optimal association therefore reduces to comparing the \cgls{tn} rate with the penalized \cgls{ntn} rate in each direction, yielding the rules in \eqref{eq:9} and \eqref{eq:10}, completing the proof.
\hfill\IEEEQED

\section{Proof of Proposition 2}
\label{append:b}
From~\eqref{eq:12}, we can write $ 	m^{r}_{\mathrm{ho}}  = K^r (2^{(1-\mu)\rho^r}   - 1 )^{-{1}/{\zeta^t}} $, where $K^r$ is rest of terms in~\eqref{eq:12}. Differentiating \cgls{wrt} $\mu$, we get 
{\small \begin{align*}
	\frac{\partial m^{r}_{\mathrm{ho}}}{\partial \mu} = \frac{K^r \rho^r \ln 2\, \cdot 2^{(1-\mu)\rho^r} }{\zeta^t   (2^{(1-\mu)\rho^r}   - 1 )^{{(1+\zeta^t)}/{\zeta^t}}} > 0, \mu \in [0,1), \rho^r > 0.
\end{align*}}Similarly, 	differentiating \cgls{wrt} $\rho^r$, we get 
{\small \begin{align*}
	\frac{\partial m^{r}_{\mathrm{ho}}}{\partial \rho^r} = -  \frac{K^r (1-\mu) \ln 2\, \cdot 2^{(1-\mu)\rho^r} }{\zeta^t   (2^{(1-\mu)\rho^r}   - 1 )^{{(1+\zeta^t)}/{\zeta^t}}} < 0, \mu \in [0,1), \rho^r > 0.
\end{align*}}As the partial derivative \cgls{wrt} $\mu$ is strictly greater than $0$, $m^{r}_{\mathrm{ho}}$ is strictly increasing \cgls{wrt} $\mu$. Similarly, $m^{r}_{\mathrm{ho}}$ is strictly decreasing \cgls{wrt} $\rho^r$. \hfill \IEEEQED

	\bibliographystyle{IEEEtran}
	\bibliography{IEEEtrancfg,IEEEabrv,ref}

\end{document}